\documentclass[a4paper,twocolumn,11pt]{quantumarticle}
\pdfoutput=1
\usepackage[utf8]{inputenc}
\usepackage[english]{babel}
\usepackage[T1]{fontenc}
\usepackage{hyperref}
\usepackage{physics}
\usepackage{tikz}
\usepackage{amsmath}
\usepackage{amsfonts}
\usepackage{comment}
\usepackage{quantikz}
\usepackage{booktabs}
\usepackage{multirow}
\usepackage{placeins}

\newcommand{\Fone}{\mathrm{F}_1}
\newcommand{\TP}{\text{TP}}
\newcommand{\TN}{\text{TN}}
\newcommand{\FP}{\text{FP}}
\newcommand{\FN}{\text{FN}}

\newcommand{\comments}[1]{#1}

\begin{document}

\title{Adaptive Quantum Kernels for Small-Data Classification}

\author{Dario Melegari}
\affiliation{Dipartimento di Fisica, Universit\`a di Genova, via Dodecaneso 33, I-16146, Genova, Italy}
\affiliation{INFN - Sezione di Genova, via Dodecaneso 33, I-16146, Genova, Italy}
\email{dario.melegari@edu.unige.it}
\orcid{0009-0009-3024-5061}

\author{Alessandro Verri}
\affiliation{Dept. of Informatics, Bioengineering, Robotics, and Systems Engineering (DIBRIS), Polytechnic School of Genoa University, Genova, Italy}
\affiliation{MaLGa, Department of Computer Science, Bioengineering, Robotics and Systems Engineering, University of Genoa, Italy}

\author{Paolo Solinas}
\affiliation{Dipartimento di Fisica, Universit\`a di Genova, via Dodecaneso 33, I-16146, Genova, Italy}
\affiliation{INFN - Sezione di Genova, via Dodecaneso 33, I-16146, Genova, Italy}
\orcid{0000-0002-3764-7671}

\maketitle

\begin{abstract}
In this work, we propose a quantum machine learning approach based on adaptive quantum kernels and evaluate \comments{its classification performance} on five small, real-world datasets. The training procedure consists of two stages. First, cross-validation selects the number of circuit layers and the regularization parameter. Second, kernel classifier optimization determines the circuit parameters and classifier weights. We show that this second stage is crucial for improving the classification performance. After optimization, the quantum model achieves higher mean test balanced accuracy than the selected classical baseline on four datasets and comparable performance on the remaining dataset. When all classical methods considered are included in the comparison, the quantum model achieves higher test balanced accuracy in $20$ of the $25$ comparisons across datasets and train--test splits ($80\%$ of cases).
\end{abstract}

\section{Introduction}\label{sec_introduction}

Kernel methods use similarities between data samples to make predictions~\cite{hastie2009elements,scholkopf2002learning}. For example, in binary classification problems, each sample belongs to one of two classes, and training examples have labels that identify their class. In quantum machine learning, similarities can be defined by encoding the samples into quantum states and computing their overlaps~\cite{Schuld_Killoran_2019,havlicek2019supervised}.

\comments{While} quantum kernels can provide an advantage over classical methods for specific abstract learning problems~\cite{liu2021rigorous,Huang_2021}, whether they improve classification on real-world datasets must also be assessed through direct comparisons with classical models.

\comments{In the quantum kernel approach, the structure of the} quantum circuit determines how the data are encoded and, \comments{consequently}, which samples the kernel considers similar. 
\comments{Quantum circuits provide a flexible way to construct kernels with many adjustable parameters, whose number can be increased by adding parameterized gates or layers. These parameters allow the kernel itself to be adapted during training, whereas the standard classical kernels considered here have a prescribed functional form controlled by a small number of hyperparameters.}
\comments{However,} a large quantum state space alone does not ensure good classification performance. The kernel must capture differences that are relevant to the class labels and allow the model to classify new samples correctly~\cite{Huang_2021}.

In an adaptive quantum kernel, circuit parameters are adjusted using labelled examples~\cite{hubregtsen2022training,Glick_2024,gentinetta2023alignment}. The kernel can therefore change during training, rather than being fixed in advance. To assess the resulting model, we use a training set to select the model settings and determine its parameters, and a separate test set to measure its classification performance~\cite{cawley2010}.

\comments{This adaptive behaviour is typical of neural networks~\cite{hastie2009elements}. However, when trained on small datasets, neural networks may overfit or exhibit poor classification performance. Our analysis focuses on such datasets and investigates whether adaptive quantum kernels can achieve high classification performance.
}

\comments{
We implement the adaptive quantum kernel approach to study five small, real-world binary datasets}, namely Haberman's Survival~\cite{haberman_survival_43}, Heart Disease~\cite{heart_disease_45}, QSAR biodegradation~\cite{qsar_biodegradation_254}, Indian Liver Patient~\cite{ilpd_225}, and Raisin~\cite{raisin_850}. These datasets contain approximately $10^2$--$10^3$ samples. We compare the quantum model with neural networks, classical kernel methods and other classifiers.

\begin{figure*}[t]
  \centering
  \includegraphics[width=\textwidth]{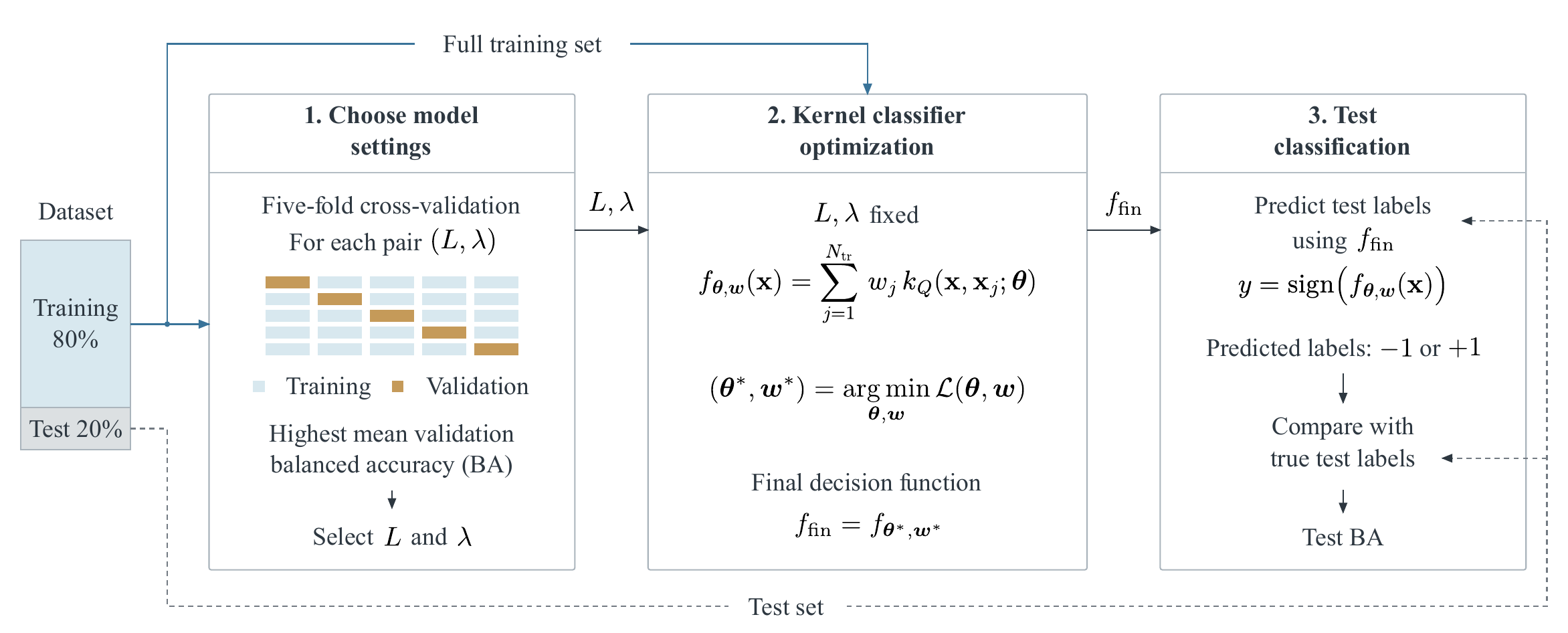}
  \caption{Quantum classification procedure considered in this work. Starting from a splitting $80/20$ of the dataset, in step 1, we select the number of circuit layers $L$ and the regularization parameter $\lambda$ by five-fold cross-validation on the training data (Sec.~\ref{sec_quantum_model_selection}). Each layer encodes the input and contains adjustable circuit operations, while $\lambda$ controls a penalty used to limit overfitting. In step 2, we keep $L$ and $\lambda$ fixed and determine the circuit parameters $\boldsymbol{\theta}$ and classifier weights $\boldsymbol{w}$ by minimizing the loss on the full training set (Sec.~\ref{sec_test_classification}, Eq.~\eqref{eq_joint_logistic}). The decision function $f_{\boldsymbol{\theta},\boldsymbol{w}}$ combines kernel similarities to training samples with the classifier weights (Eq.~\eqref{eq_f_func_def}). In step 3, we use the final decision function $f_{\mathrm{fin}}$ to predict test labels and compare them with the true labels. In the prediction rule, $\operatorname{sign}(0)=+1$. Balanced accuracy (BA) is the average of the fractions classified correctly in each class (Eq.~\eqref{eq_balanced_accuracy}). The five repetitions with different initial circuit parameters are described in Sec.~\ref{sec_results}.}
  \label{fig_diagram}

\end{figure*}

\comments{Our training procedure consists of two steps borrowed from classical machine learning: cross-validation and kernel classifier optimization.
Figure~\ref{fig_diagram} summarizes the complete classification procedure, including test classification after model selection and kernel classifier optimization.
On the datasets studied, this procedure often yields higher test balanced accuracy than the classical model selected by cross-validation.
}

The paper is organized as follows. Section~\ref{sec_quantum_kernels} introduces quantum kernels and the amplitude-encoding circuit used in this work. Section~\ref{sec_training_and_hyperparameter_tuning} defines the classification model and describes cross-validation, kernel classifier optimization, and test classification. Section~\ref{sec_experiments_and_results} presents the datasets, experimental protocol, classical baseline, and results. Finally, Section~\ref{sec_conclusions} summarizes the main findings and discusses possible future developments.

\section{Quantum kernels}\label{sec_quantum_kernels}

Kernel methods base classification on the similarities between data samples~\cite{hastie2009elements,scholkopf2002learning}. A dataset consists of $N$ samples and their labels, $\mathcal{D}=\{(\boldsymbol{x}_i,y_i)\}_{i=1}^N$. Each sample is described by $d$ features, whose numerical values form the vector $\boldsymbol{x}_i\in\mathbb{R}^d$. Its label $y_i\in\{-1,+1\}$ identifies its class.

To compare two samples $\boldsymbol{x}$ and $\boldsymbol{x}'$, we introduce a function $\phi:\mathbb{R}^d\to\mathcal{H}$, where $\mathcal{H}$ is a Hilbert space with inner product $\langle\cdot,\cdot\rangle_{\mathcal{H}}$~\cite{scholkopf2002learning}. This function, called a feature map, associates each sample with a vector in $\mathcal{H}$. We define the kernel as the inner product of the transformed vectors,
\begin{equation}\label{eq_kernel_inner_product}
 k(\boldsymbol{x},\boldsymbol{x}')=\langle\phi(\boldsymbol{x}),\phi(\boldsymbol{x}')\rangle_{\mathcal{H}}.
\end{equation}

We compute inner products in $\mathcal{H}$ by evaluating the kernel function directly on the input vectors, without explicitly applying the feature map $\phi$. This is known as the kernel trick~\cite{scholkopf2002learning}.

For a set of $N$ samples, we form the kernel matrix
$K\in\mathbb{R}^{N\times N}$ with entries
\begin{equation}\label{eq_kernel_matrix}
    K_{ij}=k(\boldsymbol{x}_i,\boldsymbol{x}_j).
\end{equation}
Each entry $K_{ij}$ gives the kernel similarity between
samples $\boldsymbol{x}_i$ and $\boldsymbol{x}_j$ \cite{scholkopf2002learning}. Throughout the manuscript, we use lowercase $k$ for a kernel function and uppercase $K$ for its matrix on a specified set of samples.

\comments{The functional form of a classical kernel is a design choice that specifies how similarities between samples are measured.} Commonly used classical kernels include the linear, polynomial, Gaussian radial basis function (RBF), and sigmoid kernels~\cite{hastie2009elements}. The linear kernel is the scalar product of the input vectors, $k(\boldsymbol{x},\boldsymbol{x}')=\boldsymbol{x}^{\mathsf T}\boldsymbol{x}'$. The polynomial kernel is $k(\boldsymbol{x},\boldsymbol{x}')=(\gamma\boldsymbol{x}^{\mathsf T}\boldsymbol{x}'+c)^m$, where $m$ is the degree, $\gamma$ is a scale factor, and $c$ is a constant term. The Gaussian radial basis function (RBF) kernel is $k(\boldsymbol{x},\boldsymbol{x}')=\exp(-\gamma\|\boldsymbol{x}-\boldsymbol{x}'\|^2)$, where $\|\boldsymbol{x}-\boldsymbol{x}'\|$ is the Euclidean distance between the two input vectors, and $\gamma>0$ controls how rapidly similarity decreases as this distance increases.

\comments{Kernel methods can also be formulated using quantum states ~\cite{Schuld_Killoran_2019,havlicek2019supervised}.}
\comments{Indeed}, the Hilbert-space formalism of quantum mechanics provides a natural setting for constructing kernels from inner products between quantum states~\cite{Schuld_Killoran_2019}. A quantum feature map associates each input sample $\boldsymbol{x}$ with a quantum state $\ket{\psi(\boldsymbol{x})}$. Specifically, a sample-dependent unitary transformation $U(\boldsymbol{x})$ maps the initial $n$-qubit state $\ket{0}^{\otimes n}$ to the state associated with the sample~\cite{havlicek2019supervised},
\begin{equation}
 \ket{\psi(\boldsymbol{x})}
 =U(\boldsymbol{x})\ket{0}^{\otimes n}.
\end{equation}

This procedure is usually called "encoding" since the sample information is encoded in the quantum state.  Common encoding methods include basis encoding~\cite{Schuld_Killoran_2019}, angle encoding~\cite{Schuld_2018}, and amplitude encoding~\cite{schuld2020circuitcentric}. In this work, we use amplitude encoding, in which the sample information is encoded in the quantum state amplitudes. The procedure is defined in detail in Sec.~\ref{sec_quantum_circuit_architecture}.

With these definitions, the quantum kernel \eqref{eq_kernel_inner_product} between two samples is defined as the squared modulus of the inner product between their states~\cite{Schuld_2018,havlicek2019supervised},
\begin{eqnarray}\label{eq_quantum_kernel}
 k_Q(\boldsymbol{x},\boldsymbol{x}')
 &=&|\langle\psi(\boldsymbol{x}')|\psi(\boldsymbol{x})\rangle|^2
 \nonumber\\
 &=&\big|\langle0|^{\otimes n}U^\dagger(\boldsymbol{x}')
 U(\boldsymbol{x})|0\rangle^{\otimes n}\big|^2.
\end{eqnarray}

In addition, we take advantage of the fact that quantum operations composing the quantum circuit $U(\boldsymbol{x})$ can be parametrized ~\cite{hubregtsen2022training}. In other words, we construct a unitary transformation that, on one hand, encodes the information about the sample $\boldsymbol{x}$ and, on the other hand, has \comments{$p$} free adjustable parameters $\boldsymbol{\theta}\in[0,2\pi)^p$ (see next section for more details). With these adjustments, the quantum kernel reads
\begin{eqnarray}\label{eq_parametrized_quantum_kernel}
 k_Q(\boldsymbol{x},\boldsymbol{x}';\boldsymbol{\theta})
 &=&|\langle\psi(\boldsymbol{x}';\boldsymbol{\theta})|\psi(\boldsymbol{x};\boldsymbol{\theta})\rangle|^2 \nonumber \\
 &=&\big|\langle0|^{\otimes n}U^\dagger(\boldsymbol{x}',\boldsymbol{\theta})\nonumber \\
 &&\hspace{2.5em}\times U(\boldsymbol{x},\boldsymbol{\theta})|0\rangle^{\otimes n}\big|^2.
\end{eqnarray}

In practice, given two samples $\boldsymbol{x}$ and $\boldsymbol{x}'$ from the dataset, evaluating the above quantum kernel on a quantum computer requires the following steps \comments{(see Fig. \ref{fig_kernel_evaluation_expanded})}. 

First, we prepare $\ket{0}^{\otimes n}$, then apply the unitary transformation $U(\boldsymbol{x},\boldsymbol{\theta})$ followed by the inverse circuit $U^\dagger(\boldsymbol{x}',\boldsymbol{\theta})$, and, finally, perform a measurement of the $n$-qubit system. The probability of obtaining zero on every qubit is the kernel value in Eq.~\eqref{eq_parametrized_quantum_kernel}~\cite{havlicek2019supervised,hubregtsen2022training}.

\subsection{Quantum circuit architecture}\label{sec_quantum_circuit_architecture}

To construct the unitary operator $U(\boldsymbol{x},\boldsymbol{\theta})$, we use $L$ layers, indexed by $\ell=1,\ldots,L$~\cite{McClean_2018}. Each layer has independent circuit parameters $\boldsymbol{\theta}_\ell$ and combines the sample encoding transformation $U_{\mathrm{amp}}(\boldsymbol{x})$ with a parametrized (or variational) transformation $U_{\mathrm{var}}(\boldsymbol{\theta}_\ell)$.

Amplitude encoding maps the normalized components of an input vector as amplitudes of a quantum state~\cite{schuld2020circuitcentric}. 
We denote the encoding operation by
$U_{\mathrm{amp}}(\boldsymbol{x})$. 
For an input vector with $d$ features, amplitude encoding requires $n=\lceil\log_2 d\rceil$ qubits, where $\lceil\cdot\rceil$ rounds up to the nearest integer. For a generic input vector $\boldsymbol{x}$, it prepares the state
\begin{equation}\label{eq_amplitude_embedding}
 U_{\mathrm{amp}}(\boldsymbol{x})\ket{0}^{\otimes n}
 =\frac{1}{\|\boldsymbol{x}\|_2}\sum_{j=0}^{d-1}x_j\ket{j},
\end{equation}
where $\|\boldsymbol{x}\|_2=\sqrt{\sum_{j=0}^{d-1}x_j^2}$ is the norm of the input vector, and $\ket{j}$ denotes the $n$-qubit computational basis state.

\comments{Notice that} the number of qubits required by the amplitude encoding grows logarithmically with $d$, and, for a general input vector, preparing this state requires a number of one- and two-qubit gates proportional to $d$~\cite{mottonen2005transformation,schuld2020circuitcentric}.

\comments{We use a circuit architecture inspired by data reuploading~\cite{Perez_Salinas_2020} which consists of repeating the encoding of the data and the parametrized circuit.
It has been shown that this data reuploading procedure can improve classification accuracy~\cite{Perez_Salinas_2020}.}
\comments{That is,} in each layer, the parametrized circuit $U_{\mathrm{var}}(\boldsymbol{\theta}_\ell)$ is followed by the encoding operation $U_{\mathrm{amp}}(\boldsymbol{x})$.
The unitary operator for layer $\ell$ is
\begin{equation}\label{eq_circuit_layer}
 U_\ell(\boldsymbol{x},\boldsymbol{\theta}_\ell)
 =U_{\mathrm{amp}}(\boldsymbol{x})U_{\mathrm{var}}(\boldsymbol{\theta}_\ell).
\end{equation}
The circuit $U_{\mathrm{var}}(\boldsymbol{\theta}_\ell)$ is a sequence of parametrized single-qubit logical gates and two-qubit controlled-NOT gates
~\cite{nielsen_chuang_2010}.
The full description is given in Appendix~\ref{app_quantum_gates}.
By taking a total of $L$ layers, i.e., $\ell=1,\ldots, L$, we effectively increase the number of adjustable parameters and, thus, increase the expressivity of the quantum circuit~\cite{sim2019expressibility}.

We construct the state-preparation circuit $U(\boldsymbol{x},\boldsymbol{\theta})$ as follows (see Appendix~\ref{app_quantum_gates} for the technical details).
Starting from $\ket{0}^{\otimes n}$, we first apply a Hadamard gate $H$ to each qubit~\cite{nielsen_chuang_2010}. We then apply $L$ layer transformations \eqref{eq_circuit_layer}. The complete circuit is
\begin{equation}\label{eq_pqc}
\begin{aligned}
 U(\boldsymbol{x},\boldsymbol{\theta})
 ={} U_L(\boldsymbol{x},\boldsymbol{\theta}_L) \cdots U_1(\boldsymbol{x},\boldsymbol{\theta}_1)H^{\otimes n},
\end{aligned}
\end{equation}
where $\boldsymbol{\theta}=(\boldsymbol{\theta}_1,\ldots,\boldsymbol{\theta}_L)$ collects the circuit parameters of all layers. This circuit prepares the state $\ket{\psi(\boldsymbol{x};\boldsymbol{\theta})}=U(\boldsymbol{x},\boldsymbol{\theta})\ket{0}^{\otimes n}$ used in the quantum kernel of Eq.~\eqref{eq_parametrized_quantum_kernel}. 
\\
We then apply the inverse operation
$U^\dagger(\boldsymbol{x}',\boldsymbol{\theta})$,
obtained by reversing the gate order in
$U(\boldsymbol{x}',\boldsymbol{\theta})$ and replacing
each gate by its inverse~\cite{nielsen_chuang_2010}.
Finally, we measure all qubits. The probability
of obtaining zero on every qubit gives the kernel
in Eq.~\eqref{eq_parametrized_quantum_kernel}.

As discussed in Sec. \ref{sec_quantum_model_selection}, we treat the number of circuit layers $L$ as a hyperparameter. This allows the model selection procedure to determine the number of layers, and thus the degree of expressivity, best suited to classifying a given dataset.

\begin{figure*}[t]
\centering
\includegraphics[width=\textwidth]{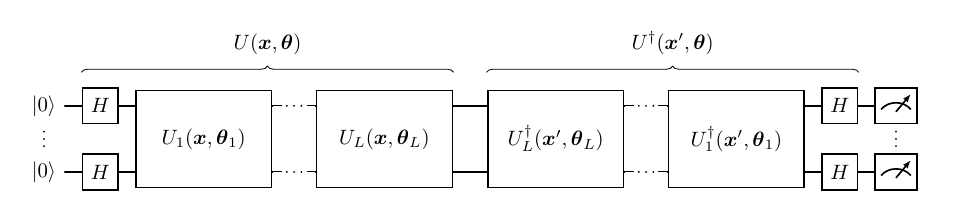}
\caption{Circuit used to evaluate the quantum kernel in Eq.~\eqref{eq_parametrized_quantum_kernel}. The braces indicate $U(\boldsymbol{x},\boldsymbol{\theta})$ and $U^\dagger(\boldsymbol{x}',\boldsymbol{\theta})$ from Eq.~\eqref{eq_pqc}. Each block $U_\ell(\boldsymbol{x},\boldsymbol{\theta}_\ell)$ for $\ell = 1, \dots, L$ is a layer defined in Eq.~\eqref{eq_circuit_layer}. Horizontal dots indicate intermediate layers, applied in the order $1,\ldots,L$ for $U(\boldsymbol{x}, \boldsymbol{\theta})$ and $L,\ldots,1$ in the implementation of $U^{\dagger}(\boldsymbol{x}', \boldsymbol{\theta})$. Both $U(\boldsymbol{x}, \boldsymbol{\theta})$ and $U^{\dagger}(\boldsymbol{x}', \boldsymbol{\theta})$ use the same circuit parameters $\boldsymbol{\theta}$. The probability of measuring zero on every qubit gives $k_Q(\boldsymbol{x},\boldsymbol{x}';\boldsymbol{\theta})$.}
\label{fig_kernel_evaluation_expanded}
\end{figure*}

Figure~\ref{fig_kernel_evaluation_expanded} shows the complete circuit used to evaluate the quantum kernel.

\section{Model selection and classification}\label{sec_training_and_hyperparameter_tuning}

To compare quantum and classical classification performance, we follow a standard procedure from classical machine learning~\cite{hastie2009elements,cawley2010}.
\comments{We first perform model selection by cross-validation on the training data. With the selected hyperparameters fixed, we then optimize the model parameters on the training set and evaluate the resulting classifier on a separate test set.}

\comments{More specifically, } given a dataset $\mathcal{D}$ of $N$ samples, we split it into a training set of $N_{\mathrm{tr}}$ labelled samples and a test set, composed of $N_{\mathrm{te}}$ samples, so that $N_{\mathrm{tr}} + N_{\mathrm{te}} = N$. 
For the training set, we construct the quantum kernel matrix $K_{\boldsymbol{\theta}}\in\mathbb{R}^{N_{\mathrm{tr}}\times N_{\mathrm{tr}}}$ [Eq.~\eqref{eq_kernel_matrix}], with entries $(K_{\boldsymbol{\theta}})_{ij}=k_Q(\boldsymbol{x}_i,\boldsymbol{x}_j;\boldsymbol{\theta})$, as defined in Eq.~\eqref{eq_parametrized_quantum_kernel}. For a generic input $\boldsymbol{x}$, we define the decision function~\cite{scholkopf2002learning,scholkopf2001representer}
\begin{equation}\label{eq_f_func_def}
 f_{\boldsymbol{\theta},\boldsymbol{w}}(\boldsymbol{x})
 =\sum_{j=1}^{N_{\mathrm{tr}}}w_j k_Q(\boldsymbol{x},\boldsymbol{x}_j;\boldsymbol{\theta}).
\end{equation}
The coefficients $w_j$ are optimizable model parameters, called classifier weights. We collect them in the vector $\boldsymbol{w}\in\mathbb{R}^{N_{\mathrm{tr}}}$. Each weight $w_j$ multiplies the kernel function $k_Q$ defined in Eq.~\eqref{eq_parametrized_quantum_kernel} between the input $\boldsymbol{x}$ and the training sample $\boldsymbol{x}_j$. 

The classification consists in assigning the label $y$ to the data $\boldsymbol{x}$ depending on the value of $f(\boldsymbol{x})$.
More specifically, we assign $y=+1$ to $\boldsymbol{x}$ when $f(\boldsymbol{x})\geq0$ and label $y=-1$ otherwise. 

The circuit parameters $\boldsymbol{\theta}$ and classifier weights $\boldsymbol{w}$ are determined by minimizing the regularized logistic loss function~\cite{hastie2009elements,zhu2005klr}
\begin{eqnarray}\label{eq_joint_logistic}
\mathcal{L}(\boldsymbol{\theta},\boldsymbol{w})
&=& \frac{1}{N_{\mathrm{tr}}}
\sum_{i=1}^{N_{\mathrm{tr}}}\rho_i
\log\!\left(1+e^{-y_i f_{\boldsymbol{\theta},\boldsymbol{w}}(\boldsymbol{x}_i)}\right)
\nonumber\\
&&{}+\frac{\lambda}{2}
\boldsymbol{w}^{\mathsf T}K_{\boldsymbol{\theta}}\boldsymbol{w},
\end{eqnarray}
where the coefficients $\rho_i$ account for unequal class sizes~\cite{scikit_class_weight_documentation} and remain fixed during minimization. Namely, 
\begin{equation}\label{eq_class_balancing}
 \rho_i=\frac{N_{\mathrm{tr}}}{2N_{y_i}},
\end{equation}
where $N_{y_i}$ is the number of training samples with label $y_i$. Samples in the less frequent class receive larger coefficients. If the two classes contain the same number of samples, then $\rho_i=1$ for every sample. 

The first term in Eq.~\eqref{eq_joint_logistic} penalizes disagreement with the labels of the training set. The second contribution includes an adjustable parameter $\lambda$, and it acts as a regularization penalty to limit overfitting. This occurs when the model adapts too well to fit details specific to the training samples, but it performs poorly when used to classify new data samples~\cite{hastie2009elements,scholkopf2002learning}. The coefficient $\lambda\geq0$ controls the strength of this penalty.

For fixed $L$ and $\lambda$, the optimal $\boldsymbol{\theta}^*$ and $\boldsymbol{w}^*$ are obtained by minimizing the loss in Eq. \eqref{eq_joint_logistic} 

\begin{equation}\label{eq_loss_minimization}
    (\boldsymbol{\theta}^*,\boldsymbol{w}^*) = \operatorname*{arg\,min}_{\boldsymbol{\theta},\boldsymbol{w}} \mathcal{L}(\boldsymbol{\theta},\boldsymbol{w}).
\end{equation}

Using $\boldsymbol{\theta}^*$ and $\boldsymbol{w}^*$ from Eq.~\eqref{eq_loss_minimization}, we evaluate $f_{\boldsymbol{\theta}^*,\boldsymbol{w}^*}$ [Eq.~\eqref{eq_f_func_def}] on each of the $N_{\mathrm{te}}$ test samples and assign a label from its sign according to the rule above. To measure classification performance on the test set, we compare the predicted labels with the true labels and compute balanced accuracy $\mathrm{BA}$~\cite{Brodersen_2010} as
\begin{equation}\label{eq_balanced_accuracy}
    \mathrm{BA}=\frac{\mathrm{TPR}+\mathrm{TNR}}{2}.
\end{equation}
The true positive rate ($\mathrm{TPR}$) is the fraction of samples with label $+1$ classified correctly. The true negative rate ($\mathrm{TNR}$) is the corresponding fraction for label $-1$. Further performance metrics are defined in Appendix~\ref{app_figures_of_merit}. 

The remaining question is how to determine the values of $L$, $\lambda$, $\boldsymbol{\theta}$, and $\boldsymbol{w}$. 
This is done in two steps (see Fig.~\ref{fig_diagram}), cross-validation and \emph{kernel classifier optimization}.

\subsection{Cross-validation}\label{sec_quantum_model_selection}

The first step of the training procedure is to select the number of quantum circuit layers $L$ and the regularization parameter $\lambda$ best suited to classifying the training set. We select these hyperparameters using five-fold cross-validation~\cite{cawley2010}, corresponding to step $1$ of Fig.~\ref{fig_diagram}. This consists in dividing the training data into five training subsets of approximately equal size. 

For each $(L, \lambda)$ pair, we determine the circuit parameters $\boldsymbol{\theta}$ and classifier weights $\boldsymbol{w}$ by minimizing the loss on four of the five subsets [Eq.~\eqref{eq_loss_minimization}]. We use the remaining subset as the validation set~\cite{cawley2010}. We predict the labels of its samples using the decision function in Eq.~\eqref{eq_f_func_def} and compare the predicted labels with the true labels to compute balanced accuracy [Eq.~\eqref{eq_balanced_accuracy}].

We repeat this procedure five times, using each subset once as the validation set. For each candidate pair, we average the five balanced accuracies and select the pair $(L, \lambda)$ with the highest mean. Details of the minimization used within cross-validation are given in Appendix~\ref{app_optimization_details}.

\subsection{Kernel classifier optimization and test classification}\label{sec_test_classification}

After selecting $L$ and $\lambda$ by the cross-validation procedure discussed in the above section, we keep these hyperparameters fixed and perform kernel classifier optimization using the whole training set [Eq.~\eqref{eq_joint_logistic}], as shown in step $2$ of Fig.~\ref{fig_diagram}. This allows us to determine the classifier weights $\boldsymbol{w}$ and circuit parameters $\boldsymbol{\theta}$ that we use in the decision function [Eq.~\eqref{eq_f_func_def}] to classify the test samples.

We minimize the loss in Eq.~\eqref{eq_joint_logistic} by performing $r=1000$ iterations of Adam, a commonly used algorithm for gradient-based optimization~\cite{Kingma_2017_adam}. Appendix~\ref{app_adam_optimizer} summarizes the algorithm and provides details of our implementation [Eq.~\eqref{eq_adam_rule}].

To the best of our knowledge, the optimization procedure using both the cross-validation and kernel classifier optimization has not previously been proposed for quantum kernels. 
\comments{To highlight the effect of kernel classifier optimization, we denote the decision functions without and with this optimization by $f_0$ and $f_{\mathrm{fin}}$, respectively.
}

Indeed, in Sec. \ref{sec_experiments_and_results}, we show that it is critical to increase the classification performance.

As shown in step $3$ of Fig.~\ref{fig_diagram}, the final step of the protocol consists of classifying the test samples. We again quantify classification performance using the BA defined in Eq.~\eqref{eq_balanced_accuracy}. We classify the test samples using both decision functions, $f_0$ and $f_{\mathrm{fin}}$, and compare their performance with that of several classical models.

\section{Experiments and results}\label{sec_experiments_and_results}

\subsection{Datasets}\label{sec_datasets}

To test the adaptive quantum kernel model discussed above, we use five publicly available binary classification datasets, namely Haberman's Survival~\cite{haberman_survival_43}, Heart Disease~\cite{heart_disease_45}, QSAR biodegradation~\cite{qsar_biodegradation_254}, Indian Liver Patient~\cite{ilpd_225}, and Raisin~\cite{raisin_850}. For two datasets, we removed samples with missing feature values. After this step, the Heart Disease dataset contains $297$ samples, and the Indian Liver Patient dataset contains $579$ samples.

In Tab.~\ref{tab_datasets_summary}, we summarize the main characteristics of each dataset, including the total number of samples $N$, the number of features $d$, and the number of samples in each class. All these datasets are relatively small; only the QSAR biodegradation dataset contains more than $1000$ samples. In this limited-data regime, many classical models may struggle to achieve good classification performance.

\begin{table*}[t]
    \centering
    \renewcommand{\arraystretch}{1.2}
    \begin{tabular}{l|c|c|c|c}
        \hline
        \textbf{Dataset}
        & \textbf{$N$ samples}
        & \textbf{Classification}
        & \textbf{$d$ features}
        & \textbf{Class balance} \\
        \hline
        Haberman \cite{haberman_survival_43}
        & 306 & binary & 3 & $225 / 81$ \\
        Heart Disease \cite{heart_disease_45}
        & 297 & binary & 13 & $160 / 137$ \\
        QSAR biodegradation \cite{qsar_biodegradation_254}
        & 1055 & binary & 41 & $699 / 356$ \\
        Indian Liver Patient \cite{ilpd_225}
        & 579 & binary & 10 & $165 / 414$ \\
        Raisin \cite{raisin_850}
        & 900 & binary & 7 & $450 / 450$ \\
        \hline
    \end{tabular}
    \caption{Summary of the datasets used in the experiments. Following the notation introduced in Sec.~\ref{sec_quantum_kernels}, $N$ denotes the total number of samples, Classification specifies the task type (binary, with labels $y_i\in\{-1,+1\}$), and $d$ denotes the number of features in each sample vector $\boldsymbol{x}_i$. The class-balance column lists the numbers of samples with labels $-1$ and $+1$, respectively.
    }
    \label{tab_datasets_summary}
\end{table*}

\comments{For each dataset separately, we rescale the input features before training to put them on comparable numerical scales, preventing features with larger numerical ranges from dominating comparisons between samples~\cite{hastie2009elements}.}
This procedure transforms each original input vector $\boldsymbol{x}_i$ into a preprocessed vector $\widetilde{\boldsymbol{x}}_i$. Both the quantum and classical models use the same preprocessed dataset $\{\widetilde{\boldsymbol{x}}_i\}_{i=1}^{N}$. In the model equations, we denote the preprocessed input vectors by $\boldsymbol{x}$. The preprocessing procedure is described in Appendix~\ref{app_datasets_and_preprocessing}.

For each dataset, we use five random train--test splits, assigning $80\%$ of the samples to training and $20\%$ to testing. Within each split, the quantum and classical models use the same training and test samples and the same five subsets for cross-validation.

\subsection{Classical baseline}\label{sec_classical_baseline}

For a comparison between quantum and classical kernels, we consider different methods such as support vector machines (SVMs)~\cite{cortes1995support} using linear, RBF, sigmoid, and polynomial kernels.
For a broader comparison, we also consider logistic regression~\cite{cox1958regression}, nearest-neighbour classifiers~\cite{cover1967nearest}, random forests~\cite{breiman2001randomforests}, and multilayer perceptrons, which are a class of neural networks~\cite{rumelhart1986learning}.

For each dataset and each train--test split, we follow the same model-selection and training protocol as for the quantum model (Sec.~\ref{sec_quantum_model_selection}). Within each comparison, we use five-fold cross-validation to select the classical method and hyperparameter values that yield the highest mean validation balanced accuracy, defined in Eq.~\eqref{eq_balanced_accuracy}. We then fit the selected model to the full training set, keeping the hyperparameter values chosen by cross-validation fixed.

Finally, we use the selected models to classify the same test samples used for the quantum model. The candidate models and hyperparameter values are listed in Appendix~\ref{app_classical_models}.

\subsection{Results}\label{sec_results}

For each dataset and split, we average the quantum test balanced accuracies over five repetitions of kernel classifier optimization with different random initial circuit parameters. 

\begin{figure}[!tbp]
\centering
\includegraphics[width=\linewidth]{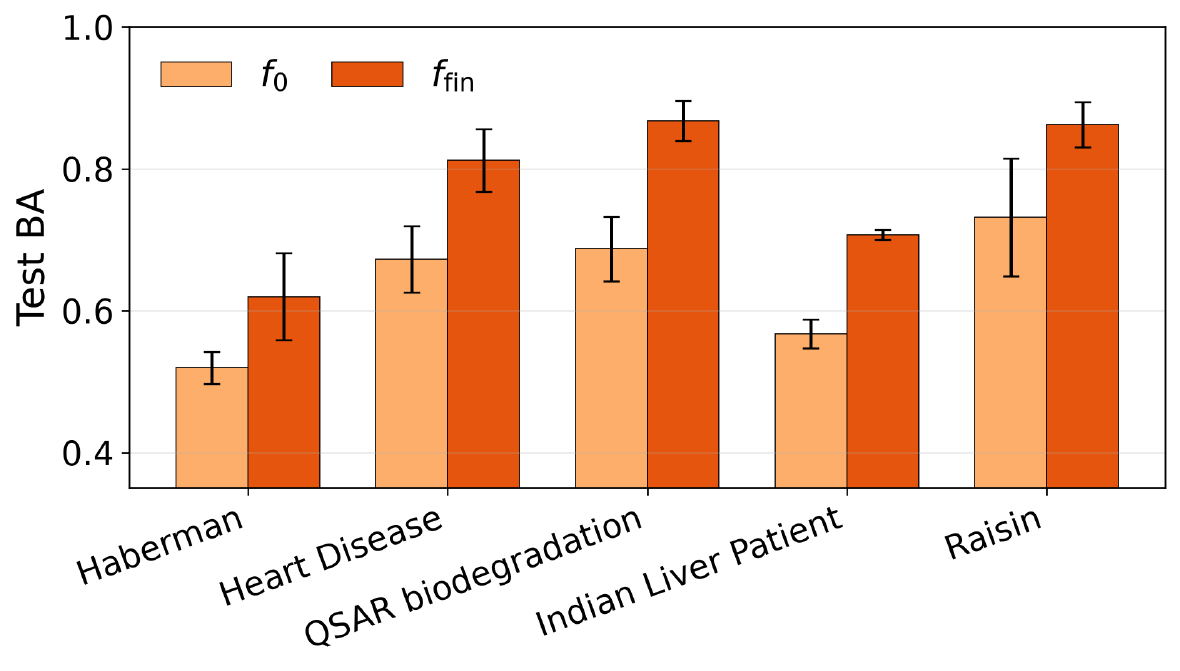}
\caption{
Mean test balanced accuracy (see Eq.~\eqref{eq_balanced_accuracy}), for $f_0$ at the beginning of training and $f_{\mathrm{fin}}$ after $r=1000$ iterations of kernel classifier optimization (Sec.~\ref{sec_test_classification}). For each dataset and split, we average the results for $f_0$ and $f_{\mathrm{fin}}$ over five random initializations of the circuit parameters $\boldsymbol{\theta}$. Bars show the means across the five train--test splits, while error bars show the standard deviations across these splits.
}
\label{fig_initial_final_quantum}
\end{figure}

We first analyse the effect of kernel classifier optimization on classification performance. Figure~\ref{fig_initial_final_quantum} shows the mean test BA obtained using the decision functions, $f_0$ and $f_{\mathrm{fin}}$, \comments{without and with the kernel classifier optimization, respectively.}

The kernel classifier optimization improves the mean BA across all five datasets, with an average gain of $13.8$ percentage points. The largest mean gain, $18.1$ percentage points, is observed for the QSAR biodegradation dataset.

As a second step, we compare the quantum and classical methods listed in Sec.~\ref{sec_classical_baseline} selected by cross-validation on the training data, as described in Sec.~\ref{sec_classical_baseline}. For each dataset and train--test split, we select the classical method and its hyperparameters by cross-validation on the training data. We compare the resulting classical test balanced accuracy with the test balanced accuracy for $f_{\mathrm{fin}}$. Similar results are obtained when the classical comparison is restricted to kernel methods.

\begin{figure}[!tbp]
\centering
\includegraphics[width=\linewidth]{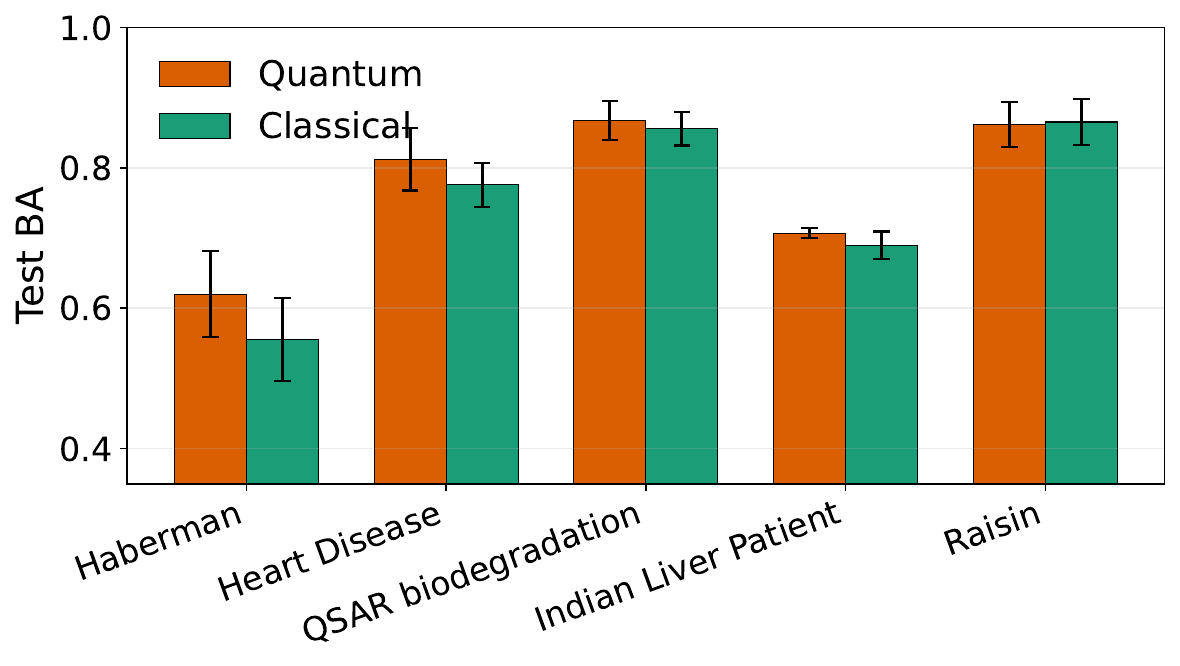}
\caption{
Mean test balanced accuracies (see Eq.~\eqref{eq_balanced_accuracy}), obtained with the quantum and classical methods. For each dataset and split, we select the classical method and its hyperparameters by cross-validation on the training data, considering all methods listed in Sec.~\ref{sec_classical_baseline}. The quantum value for $f_{\mathrm{fin}}$ is the average over five repetitions. Bars show the means across the five train--test splits, and error bars show the standard deviations across these splits.
}
\label{fig_mean_performance_new}
\end{figure}

Figure~\ref{fig_mean_performance_new} shows that the quantum method achieves higher mean test balanced accuracy on four of the five datasets, while the quantum and classical methods achieve comparable values on the Raisin dataset. Therefore, the quantum approach remains competitive on these five datasets compared to all the classical methods considered.

The average BA comparison presented in Fig.~\ref{fig_mean_performance_new} hides some important information about how the quantum kernels perform on the single splits. To highlight this, we calculate the difference in test balanced accuracy  
\begin{equation}\label{eq_paired_delta}
 \Delta_s=\mathrm{BA}_s^Q-\mathrm{BA}_s^C,
\end{equation}
for each split $s$ (with $s=1,\ldots,5$).
In the above equation, $\mathrm{BA}_s^Q$ is the quantum test balanced accuracy for $f_{\mathrm{fin}}$, averaged over the five repetitions. The quantity $\mathrm{BA}_s^C$ is the test balanced accuracy obtained using the classical method selected from all methods in Sec.~\ref{sec_classical_baseline}. Positive values of $\Delta_s$ indicate higher quantum test balanced accuracy, while negative values indicate higher classical test balanced accuracy.

\begin{figure}[!tbp]
\centering
\includegraphics[width=\linewidth]{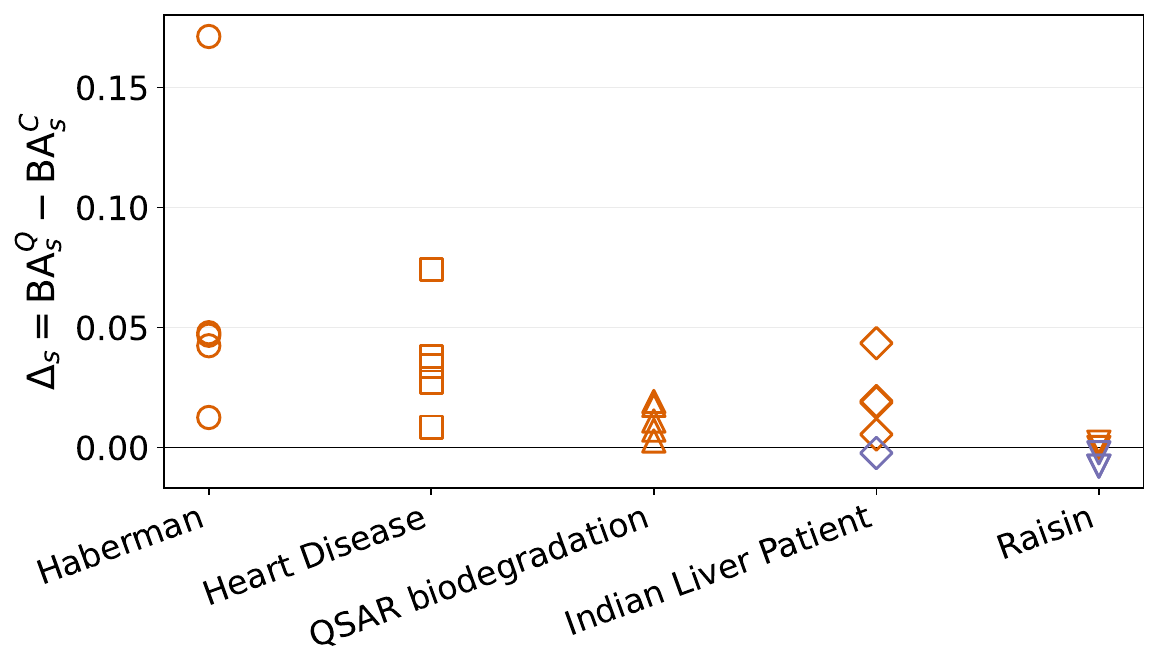}
\caption{
Difference in test balanced accuracy $\Delta_s$, defined in Eq.~\eqref{eq_paired_delta}, between the quantum results for $f_{\mathrm{fin}}$ and the results obtained after selecting among all classical methods listed in Sec.~\ref{sec_classical_baseline}. Each quantum value is the average over five repetitions for the corresponding dataset and split. Each symbol represents one train--test split, and different symbols identify the datasets. Positive values indicate higher quantum test balanced accuracy, while negative values indicate higher classical test balanced accuracy.
}
\label{fig_delta_new}
\end{figure}

Figure~\ref{fig_delta_new} shows $\Delta_s$ for each dataset and train--test split. The quantum test balanced accuracy is higher in $20$ of the $25$ comparisons ($80\%$). The classical test balanced accuracy is higher in four comparisons, and the two values are equal in one.
Notice that the quantum kernel classification always performs better than the classical ones for three datasets (Haberman, Heart Disease, and QSAR
biodegradation).
It performs significantly better for the Indian Liver Patient dataset.
The cases in which the classical classification performs better are mainly in the Raisin dataset, but the differences are too small to draw definitive conclusions.

\section{Conclusion}\label{sec_conclusions}

In this work, we investigated whether adaptive quantum kernels can compete with classical methods for classification on small datasets. Following the procedure in Fig.~\ref{fig_diagram}, we first used cross-validation to select two model hyperparameters, the number of circuit layers $L$ and the regularization parameter $\lambda$. We then performed kernel classifier optimization on the training set, keeping the hyperparameters chosen by cross-validation fixed. By minimizing \comments{a loss function}, we determined the circuit parameters and classifier weights, adapting both the quantum kernel and the classifier to the training data. Finally, we evaluated the resulting classifier on the test set.

\comments{The results suggest that $i)$ kernel classifier optimization is crucial for improving quantum classification performance and $ii)$ the quantum kernel approach often outperforms the classical classification methods considered here on the datasets studied.
Indeed, the quantum test balanced accuracy is higher in $20$ of the $25$ comparisons across datasets and train--test splits (Fig.~\ref{fig_delta_new}).}

\comments{We stress that}, in four of the five cases considered, we obtained a substantial improvement in classification performance with respect to classical methods, including neural networks.
Since we do not know the Bayes error for any of the five problems~\cite{hastie2009elements}, it may well be the case that for the Raisin dataset, on which our method scores similarly to the best classical method, classical methods reached the optimal result.

\comments{Future work will focus on larger datasets to assess whether the classification improvements observed here extend beyond the small-data regime. This requires access to adequate computational resources.}

\comments{Another possible development is the extension of this approach to regression problems, where the model predicts a continuous value rather than a class label, i.e., $\pm 1$ in the present case. This would allow us to investigate whether adapting the quantum kernel to the data also improves prediction accuracy beyond classification. }

\section*{Acknowledgments}

We thank S. Pignone for fruitful discussions and for his contributions to the initial development of the code. The numerical experiments were performed on GPU computing resources funded by the ERC Starting Grant project MALIN under the European Union's Horizon Europe programme (grant agreement No. 101117133).

\bibliographystyle{quantum}
\bibliography{bibliography}

@book{Schuld_2018, 
   author = {Schuld, Maria and Petruccione, Francesco}, 
   title = {Supervised Learning with Quantum Computers}, 
   year = {2018}, 
   isbn = {3319964232},
   publisher = {Springer Publishing Company, Incorporated}, 
   edition = {1st},
   doi = {10.1007/978-3-319-96424-9},
}

@book{nielsen_chuang_2010,
  author    = {Nielsen, Michael A. and Chuang, Isaac L.},
  title     = {Quantum Computation and Quantum Information: 10th Anniversary Edition},
  publisher = {Cambridge University Press},
  year      = {2010},
  doi       = {10.1017/CBO9780511976667}
}

@article{sim2019expressibility,
  author  = {Sim, Sukin and Johnson, Peter D. and Aspuru-Guzik, Alan},
  title   = {Expressibility and Entangling Capability of Parameterized Quantum Circuits for Hybrid Quantum-Classical Algorithms},
  journal = {Advanced Quantum Technologies},
  volume  = {2},
  number  = {12},
  pages   = {1900070},
  year    = {2019},
  doi     = {10.1002/qute.201900070}
}

@article{Glick_2024,
   title={Covariant quantum kernels for data with group structure},
   volume={20},
   ISSN={1745-2481},
   url={http://dx.doi.org/10.1038/s41567-023-02340-9},
   DOI={10.1038/s41567-023-02340-9},
   number={3},
   journal={Nature Physics},
   publisher={Springer Science and Business Media LLC},
   author={Glick, Jennifer R. and Gujarati, Tanvi P. and Córcoles, Antonio D. and Kim, Youngseok and Kandala, Abhinav and Gambetta, Jay M. and Temme, Kristan},
   year={2024},
   month=jan, pages={479–483} }

@inproceedings{Kingma_2017_adam,
      title={Adam: A Method for Stochastic Optimization}, 
      author={Diederik P. Kingma and Jimmy Ba},
      booktitle={International Conference on Learning Representations},
      year={2015},
      eprint={1412.6980},
      archivePrefix={arXiv},
      primaryClass={cs.LG},
      url={https://arxiv.org/abs/1412.6980}
}

@article{McClean_2018,
   title={Barren plateaus in quantum neural network training landscapes},
   volume={9},
   ISSN={2041-1723},
   url={http://dx.doi.org/10.1038/s41467-018-07090-4},
   DOI={10.1038/s41467-018-07090-4},
   number={1},
   journal={Nature Communications},
   publisher={Springer Science and Business Media LLC},
   author={McClean, Jarrod R. and Boixo, Sergio and Smelyanskiy, Vadim N. and Babbush, Ryan and Neven, Hartmut},
   year={2018},
   month=nov }

@article{Perez_Salinas_2020,
   title={Data re-uploading for a universal quantum classifier},
   volume={4},
   ISSN={2521-327X},
   url={http://dx.doi.org/10.22331/q-2020-02-06-226},
   DOI={10.22331/q-2020-02-06-226},
   journal={Quantum},
   publisher={Verein zur Forderung des Open Access Publizierens in den Quantenwissenschaften},
   author={Pérez-Salinas, Adrián and Cervera-Lierta, Alba and Gil-Fuster, Elies and Latorre, José I.},
   year={2020},
   month=feb, pages={226} }

@article{cortes1995support,
  title     = {Support-vector networks},
  author    = {Cortes, Corinna and Vapnik, Vladimir},
  journal   = {Machine Learning},
  volume    = {20},
  number    = {3},
  pages     = {273--297},
  year      = {1995},
  publisher = {Springer},
  doi       = {10.1007/BF00994018}
}

@article{breiman2001randomforests,
  title     = {Random Forests},
  author    = {Breiman, Leo},
  journal   = {Machine Learning},
  volume    = {45},
  number    = {1},
  pages     = {5--32},
  year      = {2001},
  publisher = {Springer},
  doi       = {10.1023/A:1010933404324}
}

@book{scholkopf2002learning,
  title     = {Learning with Kernels: Support Vector Machines, Regularization, Optimization, and Beyond},
  author    = {Sch\"{o}lkopf, Bernhard and Smola, Alexander J.},
  year      = {2002},
  publisher = {MIT Press},
  address   = {Cambridge, MA},
  url       = {https://mitpress.mit.edu/9780262194754/learning-with-kernels/}
}

@misc{heart_disease_45,
  author       = {Janosi, Andras and Steinbrunn, William and Pfisterer, Matthias and Detrano, Robert},
  title        = {{Heart Disease}},
  year         = {1989},
  howpublished = {UCI Machine Learning Repository},
  note         = {{DOI}: https://doi.org/10.24432/C52P4X}
}

@misc{haberman_survival_43,
  author       = {Haberman, S.},
  title        = {{Haberman's Survival}},
  year         = {1976},
  howpublished = {UCI Machine Learning Repository},
  note         = {{DOI}: https://doi.org/10.24432/C5XK51}
}

@misc{qsar_biodegradation_254,
  author       = {Mansouri, Kamel and Ringsted, Tine and Ballabio, Davide and Todeschini, Roberto and Consonni, Viviana},
  title        = {{QSAR Biodegradation}},
  year         = {2013},
  howpublished = {UCI Machine Learning Repository},
  note         = {{DOI}: https://doi.org/10.24432/C5H60M}
}

@misc{ilpd_225,
  author       = {Ramana, Bendi and Venkateswarlu, N.},
  title        = {{ILPD (Indian Liver Patient Dataset)}},
  year         = {2022},
  howpublished = {UCI Machine Learning Repository},
  note         = {{DOI}: https://doi.org/10.24432/C5D02C}
}

@misc{raisin_850,
  author       = {{\c{C}}inar, Ilkay and Koklu, Murat and Tasdemir, Sakir},
  title        = {{Raisin}},
  year         = {2020},
  howpublished = {UCI Machine Learning Repository},
  note         = {{DOI}: https://doi.org/10.24432/C5660T}
}

@article{Schuld_Killoran_2019,
  title   = {Quantum Machine Learning in Feature {Hilbert} Spaces},
  author  = {Schuld, Maria and Killoran, Nathan},
  journal = {Physical Review Letters},
  volume  = {122},
  pages   = {040504},
  year    = {2019},
  doi     = {10.1103/PhysRevLett.122.040504}
}

@article{havlicek2019supervised,
  title   = {Supervised learning with quantum-enhanced feature spaces},
  author  = {Havl\'{\i}\v{c}ek, Vojt\v{e}ch and C\'orcoles, Antonio D. and 
             Temme, Kristan and Harrow, Aram W. and Kandala, Abhinav and 
             Chow, Jerry M. and Gambetta, Jay M.},
  journal = {Nature},
  volume  = {567},
  pages   = {209--212},
  year    = {2019},
  doi     = {10.1038/s41586-019-0980-2}
}

@article{liu2021rigorous,
  title   = {A rigorous and robust quantum speed-up in supervised machine learning},
  author  = {Liu, Yunchao and Arunachalam, Srinivasan and Temme, Kristan},
  journal = {Nature Physics},
  volume  = {17},
  pages   = {1013--1017},
  year    = {2021},
  doi     = {10.1038/s41567-021-01287-z}
}

@article{hubregtsen2022training,
  title   = {Training quantum embedding kernels on near-term quantum computers},
  author  = {Hubregtsen, Thomas and Wierichs, David and Gil-Fuster, Elies and 
             Derks, Peter-Jan H. S. and Faehrmann, Paul K. and Meyer, Johannes Jakob},
  journal = {Physical Review A},
  volume  = {106},
  pages   = {042431},
  year    = {2022},
  doi     = {10.1103/PhysRevA.106.042431}
}

@book{hastie2009elements,
  title={The Elements of Statistical Learning: Data Mining, Inference, and Prediction},
  author={Hastie, Trevor and Tibshirani, Robert and Friedman, Jerome},
  edition={2nd},
  year={2009},
  publisher={Springer},
  doi={10.1007/978-0-387-84858-7}
}

@article{Huang_2021,
   title={Power of data in quantum machine learning},
   volume={12},
   ISSN={2041-1723},
   url={http://dx.doi.org/10.1038/s41467-021-22539-9},
   DOI={10.1038/s41467-021-22539-9},
   number={1},
   journal={Nature Communications},
   publisher={Springer Science and Business Media LLC},
   author={Huang, Hsin-Yuan and Broughton, Michael and Mohseni, Masoud and Babbush, Ryan and Boixo, Sergio and Neven, Hartmut and McClean, Jarrod R.},
   pages={2631},
   year={2021}
  }

@INPROCEEDINGS{Brodersen_2010,
  author={Brodersen, Kay Henning and Ong, Cheng Soon and Stephan, Klaas Enno and Buhmann, Joachim M.},
  booktitle={2010 20th International Conference on Pattern Recognition}, 
  title={The Balanced Accuracy and Its Posterior Distribution}, 
  year={2010},
  volume={},
  number={},
  pages={3121-3124},
  doi={10.1109/ICPR.2010.764}}

@article{pedregosa2018scikitlearnmachinelearningpython,
      title={{Scikit-learn}: Machine Learning in {Python}},
      author={Pedregosa, Fabian and Varoquaux, Ga{\"e}l and Gramfort, Alexandre and Michel, Vincent and Thirion, Bertrand and Grisel, Olivier and Blondel, Mathieu and Prettenhofer, Peter and Weiss, Ron and Dubourg, Vincent and Vanderplas, Jake and Passos, Alexandre and Cournapeau, David and Brucher, Matthieu and Perrot, Matthieu and Duchesnay, {\'E}douard},
      journal={Journal of Machine Learning Research},
      volume={12},
      number={85},
      pages={2825--2830},
      year={2011},
      url={https://www.jmlr.org/papers/v12/pedregosa11a.html}
}

@article{cawley2010,
  author = {Cawley, Gavin C. and Talbot, Nicola L. C.},
  title = {On Over-fitting in Model Selection and Subsequent Selection Bias in Performance Evaluation},
  journal = {Journal of Machine Learning Research},
  volume = {11},
  pages = {2079--2107},
  url={https://www.jmlr.org/papers/v11/cawley10a.html},
  year = {2010}
}

@article{cox1958regression,
  author = {Cox, D. R.},
  title = {The Regression Analysis of Binary Sequences},
  journal = {Journal of the Royal Statistical Society: Series B (Methodological)},
  volume = {20},
  number = {2},
  pages = {215--232},
  year = {1958},
  doi = {10.1111/j.2517-6161.1958.tb00292.x}
}

@article{cover1967nearest,
  author = {Cover, Thomas M. and Hart, Peter E.},
  title = {Nearest Neighbor Pattern Classification},
  journal = {IEEE Transactions on Information Theory},
  volume = {13},
  number = {1},
  pages = {21--27},
  year = {1967},
  doi = {10.1109/TIT.1967.1053964}
}

@article{rumelhart1986learning,
  author = {Rumelhart, David E. and Hinton, Geoffrey E. and Williams, Ronald J.},
  title = {Learning representations by back-propagating errors},
  journal = {Nature},
  volume = {323},
  number = {6088},
  pages = {533--536},
  year = {1986},
  doi = {10.1038/323533a0}
}

@inproceedings{scholkopf2001representer,
  author = {Sch{\"o}lkopf, Bernhard and Herbrich, Ralf and Smola, Alex J.},
  title = {A Generalized Representer Theorem},
  booktitle = {Computational Learning Theory},
  editor = {Helmbold, David and Williamson, Bob},
  series = {Lecture Notes in Computer Science},
  volume = {2111},
  pages = {416--426},
  publisher = {Springer},
  year = {2001},
  doi = {10.1007/3-540-44581-1_27}
}

@article{mottonen2005transformation,
  author = {M{\"o}tt{\"o}nen, Mikko and Vartiainen, Juha J. and Bergholm, Ville and Salomaa, Martti M.},
  title = {Transformation of quantum states using uniformly controlled rotations},
  journal = {Quantum Information \& Computation},
  volume = {5},
  number = {6},
  pages = {467--473},
  year = {2005},
  doi = {10.26421/QIC5.6-5},
  eprint = {quant-ph/0407010},
  archivePrefix = {arXiv}
}

@article{schuld2020circuitcentric,
  author = {Schuld, Maria and Bocharov, Alex and Svore, Krysta M. and Wiebe, Nathan},
  title = {Circuit-centric quantum classifiers},
  journal = {Physical Review A},
  volume = {101},
  number = {3},
  pages = {032308},
  year = {2020},
  doi = {10.1103/PhysRevA.101.032308},
  eprint = {1804.00633},
  archivePrefix = {arXiv}
}

@article{xu2015block,
  author  = {Xu, Yangyang and Yin, Wotao},
  title   = {Block Stochastic Gradient Iteration for Convex
             and Nonconvex Optimization},
  journal = {SIAM Journal on Optimization},
  volume  = {25},
  number  = {3},
  pages   = {1686--1716},
  year    = {2015},
  doi     = {10.1137/140983938},
  url     = {https://doi.org/10.1137/140983938}
}

@inproceedings{joachims1999transductive,
  author    = {Joachims, Thorsten},
  title     = {Transductive Inference for Text Classification using Support Vector Machines},
  booktitle = {Proceedings of the 16th International Conference on Machine Learning},
  pages     = {200--209},
  publisher = {Morgan Kaufmann},
  year      = {1999},
  url       = {https://www.cs.cornell.edu/people/tj/publications/joachims_99c.pdf}
}

@website{scikit_class_weight_documentation,
  author = {{scikit-learn developers}},
  title  = {{scikit-learn} documentation: {compute\_class\_weight}},
  url    = {https://scikit-learn.org/stable/modules/generated/sklearn.utils.class_weight.compute_class_weight.html},
  note   = {Accessed 21 November 2026}
}

@website{scikit_metrics_documentation,
  author = {{scikit-learn developers}},
  title  = {{scikit-learn} documentation: Metrics and scoring, quantifying the quality of predictions},
  url    = {https://scikit-learn.org/stable/modules/model_evaluation.html},
  note   = {Accessed 21 November 2026}
}

@article{zhu2005klr,
  author = {Zhu, Ji and Hastie, Trevor},
  title = {Kernel Logistic Regression and the Import Vector Machine},
  journal = {Journal of Computational and Graphical Statistics},
  volume = {14},
  number = {1},
  pages = {185--205},
  year = {2005},
  doi = {10.1198/106186005X25619},
  url = {https://doi.org/10.1198/106186005X25619}
}

@website{scikit_standard_scaler_documentation,
  author = {{scikit-learn developers}},
  title = {{scikit-learn} documentation: {StandardScaler}},
  url = {https://scikit-learn.org/stable/modules/generated/sklearn.preprocessing.StandardScaler.html},
  note = {Accessed 21 November 2026}
}

@website{scikit_svc_documentation,
  author = {{scikit-learn developers}},
  title = {{scikit-learn} documentation: {SVC}},
  url = {https://scikit-learn.org/stable/modules/generated/sklearn.svm.SVC.html},
  note = {Accessed 21 November 2026}
}

@website{scikit_mlp_documentation,
  author = {{scikit-learn developers}},
  title = {{scikit-learn} documentation: {MLPClassifier}},
  url = {https://scikit-learn.org/stable/modules/generated/sklearn.neural_network.MLPClassifier.html},
  note = {Accessed 21 November 2026}
}

@website{scikit_logistic_documentation,
  author = {{scikit-learn developers}},
  title = {{scikit-learn} documentation: {LogisticRegression}},
  url = {https://scikit-learn.org/stable/modules/generated/sklearn.linear_model.LogisticRegression.html},
  note = {Accessed 21 November 2026}
}

@inproceedings{gentinetta2023alignment,
  author = {Gentinetta, Gian and Sutter, David and Zoufal, Christa and Fuller, Bryce and Woerner, Stefan},
  title = {Quantum Kernel Alignment with Stochastic Gradient Descent},
  booktitle = {2023 IEEE International Conference on Quantum Computing and Engineering (QCE)},
  volume = {1},
  pages = {256--262},
  year = {2023},
  doi = {10.1109/QCE57702.2023.00036},
  eprint = {2304.09899},
  archivePrefix = {arXiv},
  url = {https://arxiv.org/abs/2304.09899}
}

\onecolumn
\appendix

\section{Quantum gates}\label{app_quantum_gates}

\begin{figure}[htbp]
  \centering
  \includegraphics[width=0.45\textwidth]{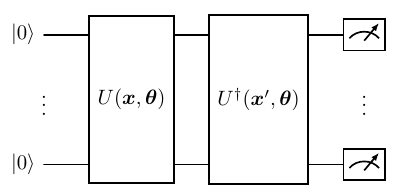}
  \caption{Circuit used to evaluate the quantum kernel in Eq.~\eqref{eq_parametrized_quantum_kernel}. Starting from $\ket{0}^{\otimes n}$, we apply the circuit $U(\boldsymbol{x},\boldsymbol{\theta})$ defined in Eq.~\eqref{eq_pqc}, followed by the inverse circuit $U^\dagger(\boldsymbol{x}',\boldsymbol{\theta})$. The probability of measuring zero on every qubit gives $k_Q(\boldsymbol{x},\boldsymbol{x}';\boldsymbol{\theta})$.}
  \label{fig_reuploading}
\end{figure}

\begin{figure}[htbp]
\centering
\includegraphics{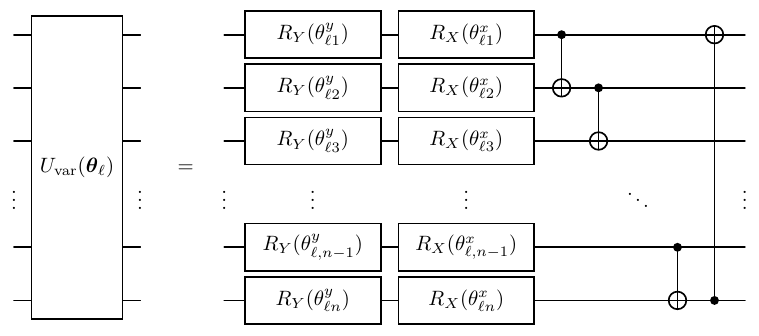}
\caption{Schematic decomposition of the parametrized operation $U_{\mathrm{var}}(\boldsymbol{\theta}_\ell)$ for $n$ qubits, as described in Sec.~\ref{sec_quantum_circuit_architecture}. Each qubit $q=1,\ldots,n$ undergoes an $R_Y(\theta^y_{\ell q})$ rotation followed by an $R_X(\theta^x_{\ell q})$ rotation. The CNOT gates then act in the order $1\to2$, $2\to3$, $\ldots$, $(n-1)\to n$, and $n\to1$, where the first qubit is the control and the second is the target.}
\label{fig_variational_block}
\end{figure}

Figure~\ref{fig_reuploading} summarizes the overlap-measurement circuit of Eq.~\eqref{eq_parametrized_quantum_kernel}. The decomposition of each variational block $U_{\mathrm{var}}(\boldsymbol{\theta}_\ell)$ is described below and shown in Fig.~\ref{fig_variational_block}.

In this section, we present the construction of the parametrized operation $U_{\mathrm{var}}(\boldsymbol{\theta}_\ell)$ used in Eq. \eqref{eq_circuit_layer}. More specifically, the operation $U_{\mathrm{var}}(\boldsymbol{\theta}_\ell)$ first applies a rotation about the $y$ axis, $R_Y(\theta^y_{\ell q})$, followed by a rotation about the $x$ axis, $R_X(\theta^x_{\ell q})$, to each qubit $q=1,\ldots,n$~\cite{nielsen_chuang_2010}. After these rotations, we couple the qubits using controlled-NOT (CNOT) gates~\cite{nielsen_chuang_2010}. We apply one gate to each pair of consecutive qubits, in the order $1\to2,\;\ldots,\;(n-1)\to n$, and then apply the gate $n\to1$. Each arrow points from the control qubit to the target qubit. The matrix representations of the gates are given below in Eqs.~\eqref{eq_gate_ry}, \eqref{eq_gate_rx}, and \eqref{eq_gate_cnot}. A pictorial description of how $U_{\mathrm{var}}(\boldsymbol{\theta}_\ell)$ is implemented can be seen in Fig.~\ref{fig_variational_block}.

Each layer contains $2n$ independent rotation angles, $\theta^y_{\ell q}$ and $\theta^x_{\ell q}$ for $q=1,\ldots,n$. Since the parameters are independent between layers, the full circuit has $p=2nL$ adjustable parameters.

In the computational basis $(\ket{0},\ket{1})$, the Hadamard gate and the rotation gates used in Sec.~\ref{sec_quantum_circuit_architecture} are~\cite{nielsen_chuang_2010}
\begin{equation}\label{eq_gate_hadamard}
 H=\frac{1}{\sqrt{2}}
 \begin{pmatrix}
  1&1\\
  1&-1
 \end{pmatrix},
\end{equation}
\begin{equation}\label{eq_gate_rx}
 R_X(\alpha)=
 \begin{pmatrix}
  \cos(\alpha/2)&-i\sin(\alpha/2)\\
  -i\sin(\alpha/2)&\cos(\alpha/2)
 \end{pmatrix},
\end{equation}
\begin{equation}\label{eq_gate_ry}
 R_Y(\alpha)=
 \begin{pmatrix}
  \cos(\alpha/2)&-\sin(\alpha/2)\\
  \sin(\alpha/2)&\cos(\alpha/2)
 \end{pmatrix},
\end{equation}
where $\alpha \in [0, 2\pi)$ is the rotation parameter.

In the computational basis $(\ket{00},\ket{01},\ket{10},\ket{11})$, with the control qubit written first, the CNOT gate is~\cite{nielsen_chuang_2010}
\begin{equation}\label{eq_gate_cnot}
 \mathrm{CNOT}=
 \begin{pmatrix}
  1&0&0&0\\
  0&1&0&0\\
  0&0&0&1\\
  0&0&1&0
 \end{pmatrix}.
\end{equation}
It leaves the target unchanged when the control is $\ket{0}$ and exchanges the target states $\ket{0}$ and $\ket{1}$ when the control is $\ket{1}$.

\FloatBarrier

\section{Figures of Merit}\label{app_figures_of_merit}

There are several ways to quantify the performance of a binary classification algorithm on a test set \cite{scikit_metrics_documentation}. Common metrics include accuracy, balanced accuracy, precision, recall, and the $\Fone$-score \cite{scikit_metrics_documentation}. All these metrics rely on the counts of true positives (TP), true negatives (TN), false positives (FP), and false negatives (FN)~\cite{hastie2009elements}. TPs and TNs are samples of the corresponding class that are classified correctly. FPs are negative samples classified as positive, while FNs are positive samples classified as negative. All counts refer to the samples on which the classifier is being evaluated.

The true positive rate $\mathrm{TPR}$ and true negative rate $\mathrm{TNR}$ introduced in Sec.~\ref{sec_training_and_hyperparameter_tuning} are defined as
\begin{align}
 & \mathrm{TPR}=\frac{\TP}{\TP+\FN},\\
 & \mathrm{TNR}=\frac{\TN}{\TN+\FP}.
\end{align}
Accuracy \cite{scikit_metrics_documentation} is the fraction of all samples classified correctly
\begin{equation}\label{eq_accuracy}
     \mathrm{A}=\frac{\TP+\TN}{\TP+\TN+\FP+\FN}.
\end{equation}
Balanced accuracy gives equal weight to the fractions classified correctly in the two classes~\cite{Brodersen_2010},
\begin{align}
 \mathrm{BA}&=\frac{\mathrm{TPR}+\mathrm{TNR}}{2}.
\end{align} 
Precision $ \mathrm{P}$ is the fraction of positive predictions that are correct
\begin{equation}
    \mathrm{P}=\frac{\TP}{\TP+\FP}.
\end{equation}
Recall $\mathrm{R}$ is the fraction of positive samples classified correctly and therefore equals $\mathrm{TPR}$
\begin{equation}
    \mathrm{R}=\frac{\TP}{\TP+\FN}=\mathrm{TPR}.
\end{equation}
The $\Fone$-score combines precision and recall through their harmonic mean~\cite{scikit_metrics_documentation}, so a high score requires both quantities to be high. It is defined as
\begin{equation}
    \Fone= 2\,\frac{\mathrm{P}\cdot\mathrm{R}}{\mathrm{P}+\mathrm{R}}.
\end{equation}

\FloatBarrier

\section{Kernel classifier optimization details}\label{app_optimization_details}

Kernel classifier optimization is defined in Sec.~\ref{sec_training_and_hyperparameter_tuning}, and each iteration follows the sequence described in Appendix~\ref{app_adam_optimizer}, using Eq.~\eqref{eq_adam_rule}. During cross-validation, we minimize the loss in Eq.~\eqref{eq_joint_logistic} using up to $700$ Adam iterations. After selecting $L$ and $\lambda$, each repetition on all training samples ends at $r=1000$. The five repetitions start from different circuit parameters and zero classifier weights, and use the same training samples. Their test balanced accuracies are averaged to obtain the quantum result for that split.

The class-balancing coefficients $\rho_i$ in Eq.~\eqref{eq_joint_logistic} are defined in Eq.~\eqref{eq_class_balancing}. We calculate them from the class counts among the samples used in each minimization, including within cross-validation. They account for class imbalance and are kept fixed during kernel classifier optimization.

\FloatBarrier

\section{Adam optimizer}\label{app_adam_optimizer}

In this section, we summarize the Adam optimization
algorithm~\cite{Kingma_2017_adam} and describe its use
in kernel classifier optimization
(Sec.~\ref{sec_test_classification}).

For a generic parameter $a$, let $a_r$ denote its value after $r$ iterations and $g_r$ the loss derivative $\partial_a\mathcal{L}$ evaluated before its next update. Here, $a$ is either a classifier weight or a circuit parameter.

For each parameter separately, Adam combines the derivatives computed for that same parameter over successive iterations. It stores weighted averages $m_r$ of the derivatives and $v_r$ of their squares, giving greater weight to more recent derivatives. At $r=0,1,\ldots$, we include the current derivative $g_r$ in these averages according to
\begin{equation}\label{eq_adam_moments}
\begin{aligned}
    m_{r+1} &= \beta_1 m_r+(1-\beta_1)g_r,\\
    v_{r+1} &= \beta_2 v_r+(1-\beta_2)g_r^2.
\end{aligned}
\end{equation}
We initialize both averages at zero, $m_0=v_0=0$,
for each weight and circuit parameter.
We then update the parameter using
\begin{equation}\label{eq_adam_rule}
    a_{r+1}=a_r-\eta\,
    \frac{m_{r+1}/(1-\beta_1^{r+1})}
    {\sqrt{v_{r+1}/(1-\beta_2^{r+1})}+\epsilon}.
\end{equation}
The coefficients $\beta_1$ and $\beta_2$ determine how
rapidly contributions from earlier derivatives decay.
The divisions by $1-\beta_1^{r+1}$ and
$1-\beta_2^{r+1}$ correct for the zero initialization
of the averages. The learning rate $\eta$ controls
the overall size of the update, while $\epsilon>0$
prevents division by zero.
In our simulations, we use $\beta_1=0.9$,
$\beta_2=0.999$, and $\epsilon=10^{-8}$,
following the default settings recommended for
Adam~\cite{Kingma_2017_adam}.

To minimize the loss in Eq.~\eqref{eq_joint_logistic},
we perform two successive Adam steps at each iteration.
This follows the standard optimization strategy of
updating one group of parameters while keeping the
other fixed~\cite{xu2015block}.
We denote the parameter vectors after $r$ iterations by $\boldsymbol{w}^{(r)}$ and $\boldsymbol{\theta}^{(r)}$.
We first update $\boldsymbol{w}^{(r)}$ to
$\boldsymbol{w}^{(r+1)}$ with $\boldsymbol{\theta}^{(r)}$
fixed, adjusting the classifier for the current kernel.
We then update $\boldsymbol{\theta}^{(r)}$ to
$\boldsymbol{\theta}^{(r+1)}$ with
$\boldsymbol{w}^{(r+1)}$ fixed, adapting the kernel
using the updated classifier.
Taken together, these two steps constitute one iteration,
with separate learning rates for the classifier
weights and circuit parameters.

For the weight update, we calculate the loss gradient analytically. At each iteration, we draw a batch of training samples uniformly without replacement and evaluate the classification term on that batch. The regularization term uses the kernel matrix of the complete training set at every iteration. Here, the training set means the samples used in the current minimization, comprising four folds during cross-validation, or all training samples after model selection.

For the circuit-parameter update, we calculate the loss gradient by automatic differentiation through the state-vector simulation. We use the complete training set for both terms of the loss, with the classifier weights fixed at their newly updated values. Each classifier weight and each circuit parameter has its own pair of Adam averages, which are maintained separately throughout the minimization.

\FloatBarrier

\section{Datasets and Preprocessing}
\label{app_datasets_and_preprocessing}

In our work, binary input features are initially encoded as $0$ and $1$. We map these values to $-1$ and $+1$, respectively. For all remaining features, we subtract the mean and divide by the standard deviation~\cite{hastie2009elements,scikit_standard_scaler_documentation}. We denote by $x_{ij}$ the original value of feature $j$ in sample $i$, that is, the $j$th component of the input vector $\boldsymbol{x}_i$. For each non-binary feature $j$, the mean and standard deviation over the $N$ dataset samples are
\begin{equation}\label{eq_feature_statistics}
\begin{aligned}
    \mu_j
    &= \frac{1}{N}\sum_{i=1}^{N}x_{ij},
    \\
    \sigma_j
    &= \sqrt{
        \frac{1}{N}
        \sum_{i=1}^{N}(x_{ij}-\mu_j)^2
    }.
\end{aligned}
\end{equation}
The standardized feature values are
\begin{equation}\label{eq_feature_standardization}
    \widetilde{x}_{ij}
    =\frac{x_{ij}-\mu_j}{\sigma_j}.
\end{equation}
Each standardized feature has zero mean and unit standard deviation over the samples used to estimate $\mu_j$ and $\sigma_j$.

In the dataset--split configurations considered in this work, we estimated these statistics using the entire dataset, including both training and test samples. This assumes that the feature values of all test samples are available before model selection and training, as in a transductive preprocessing setting~\cite{joachims1999transductive}. 

Both models use the same transformed training and test feature vectors $\widetilde{\boldsymbol{x}}_i$. For the quantum model, amplitude encoding additionally normalizes each vector as specified in Eq.~\eqref{eq_amplitude_embedding}. Feature standardization acts on each feature across samples, whereas amplitude normalization acts on each sample vector separately~\cite{schuld2020circuitcentric}.

\FloatBarrier

\section{Classical Models}\label{app_classical_models}

We implement the classical classifiers with scikit-learn~\cite{pedregosa2018scikitlearnmachinelearningpython} and use the same feature rescaling as for the quantum model (Sec.~\ref{sec_datasets}). For SVMs, logistic regression, and random forests, we use class-balancing coefficients inversely proportional to the class frequencies in the samples supplied to each method~\cite{scikit_class_weight_documentation}.

For SVMs and logistic regression, $C$ controls the inverse strength of regularization, so smaller values give a stronger penalty~\cite{scikit_svc_documentation,scikit_logistic_documentation}. We compare the values
\begin{equation*}
\begin{split}
 \mathcal{C}=\{&0.01,0.02,0.03,0.05,0.075,0.1,0.15,0.2,0.3,\\
              &0.5,0.75,1,1.5,2,3,5,10\}.
\end{split}
\end{equation*}
The candidate classifiers and their settings are as follows.
\begin{enumerate}
 \item \textbf{Support vector machines.} We use linear, RBF, sigmoid, and polynomial kernels, with $C\in\mathcal{C}$~\cite{cortes1995support}. For the nonlinear kernels, we compare $\gamma\in\{0.001,0.01,0.1,1,\texttt{scale},\texttt{auto}\}$. The option \texttt{auto} sets $\gamma=1/d$. The option \texttt{scale} divides this value by the variance of all entries in the training feature matrix~\cite{scikit_svc_documentation}. For the polynomial kernel, we compare degrees $m\in\{2,3,4,5,6,7\}$.
 \item \textbf{Logistic regression.} We use an $\ell_2$ regularization penalty, proportional to the sum of squared model coefficients, with $C\in\mathcal{C}$~\cite{cox1958regression,hastie2009elements}. We minimize the regularized logistic loss with scikit-learn's \texttt{lbfgs} optimization routine~\cite{scikit_logistic_documentation}.
 \item \textbf{Nearest-neighbour classifiers.} We compare $3$, $5$, $7$, and $11$ neighbours~\cite{cover1967nearest}. The neighbouring samples receive either equal weights or weights inversely proportional to their distance from the sample being classified.
 \item \textbf{Random forests.} We compare $100$, $200$, and $500$ trees~\cite{breiman2001randomforests}. We limit the maximum tree depth to $4$, $8$, or $16$, or leave it unrestricted. The depth limits the number of successive decisions used to classify a sample.
 \item \textbf{Multilayer perceptrons.} We compare networks with one, two, or three hidden layers~\cite{rumelhart1986learning}. Hidden layers lie between the input and output. For one hidden layer, we compare $16$, $32$, and $64$ units. For two or three hidden layers, we compare the sizes $(64,32)$, $(64,32,16)$, and $(128,64,32)$, where each entry specifies the number of units in the corresponding layer. Each unit forms a weighted sum of its inputs and adds a constant term. We use the rectified linear unit (ReLU) function $z\mapsto\max(0,z)$, which sets negative values to zero and retains positive values~\cite{scikit_mlp_documentation}.
\end{enumerate}
We determine the multilayer perceptron parameters with Adam~\cite{Kingma_2017_adam}, using a learning rate of $10^{-3}$ and an $\ell_2$ regularization coefficient chosen from $\{10^{-4},10^{-3},10^{-2}\}$. For each training run, we reserve $10\%$ of the supplied samples for internal validation and use the remaining $90\%$ to determine the network parameters. Training lasts at most $500$ epochs, where one epoch corresponds to one complete pass through the samples used to determine the parameters. After each epoch, we evaluate accuracy on the internal validation subset. We stop training early if this accuracy does not improve by at least $10^{-4}$ for $10$ consecutive epochs~\cite{scikit_mlp_documentation}. This internal validation subset is used to decide when to stop training. It is separate from the validation subset used in each fold of cross-validation to compare candidate models and hyperparameters.

For each train--test split, we select one classical classifier and its hyperparameters using the five-fold cross-validation procedure in Sec.~\ref{sec_quantum_model_selection}. We select the candidate with the highest mean validation balanced accuracy, defined in Eq.~\eqref{eq_balanced_accuracy}. For methods with adjustable model parameters, we determine these parameters again using the complete training set, with the selected hyperparameters fixed. We then evaluate the resulting classifier on the test set.

\end{document}